\documentclass[aps,prx,reprint,longbibliography,nofootinbib]{revtex4-1}
\usepackage{amsmath,amssymb,bm,graphicx}
\usepackage{xcolor}
\usepackage[colorlinks=true,linkcolor=blue!60!black,citecolor=blue!60!black,urlcolor=blue!60!black]{hyperref}

\renewcommand{\Im}{\operatorname{Im}}
\renewcommand{\Re}{\operatorname{Re}}
\newcommand{\Tr}{\operatorname{Tr}}
\newcommand{\eps}{\varepsilon}
\newcommand{\bq}{\mathbf{q}}
\newcommand{\br}{\mathbf{r}}
\newcommand{\bk}{\mathbf{k}}
\newcommand{\bE}{\mathbf{E}}
\newcommand{\bv}{\mathbf{v}}
\newcommand{\bj}{\mathbf{j}}
\newcommand{\bJ}{\mathbf{J}}
\newcommand{\bA}{\mathbf{A}}
\newcommand{\grad}{\boldsymbol{\nabla}}
\newcommand{\gradE}{\boldsymbol{\nabla}_{\!E}}
\newcommand{\Deff}{D_{\mathrm{eff}}}
\newcommand{\rmd}{\mathrm{d}}
\newcommand{\hQ}{\hat{Q}}
\newcommand{\hU}{\hat{U}}
\newcommand{\hV}{\hat{V}}
\newcommand{\hM}{\hat{M}}
\newcommand{\hN}{\hat{N}}
\newcommand{\hC}{\hat{C}}
\newcommand{\hchi}{\hat{\chi}}
\newcommand{\Lam}{\Lambda}

\begin{document}

\title{Coulomb drag thermopower of interacting electron double layers}

\author{Alex Levchenko}
\affiliation{Department of Physics, University of Wisconsin--Madison, Madison, Wisconsin 53706, USA}

\date{\today}

\begin{abstract}
We develop a theory of thermoelectric Coulomb drag in electron double layers in the diffusive regime. The approach is based on the Boltzmann-Langevin equations for density fluctuations, which we derive from the Keldysh nonlinear sigma model with particle-hole asymmetry. The method reproduces the known result for the drag resistance. We then consider a double layer in a temperature gradient and calculate the contribution of the interlayer Coulomb coupling of density fluctuations to the thermopower of each layer. This drag thermopower is determined by the temperature dependence of the interlayer part of the entropy. At low temperatures it is linear in temperature and has the sign of the diffusion thermopower of the layer. 
We give estimates for GaAs double layers and discuss the relation of our results to the interaction corrections to the thermopower of disordered conductors.
\end{abstract}

\maketitle

\section{Introduction}
\label{sec:intro}

Coulomb drag is the transfer of momentum between two spatially separated conductors by the interlayer Coulomb interaction. It is a direct probe of electron-electron scattering. The original measurements of Gramila and co-workers on GaAs double quantum wells \cite{Gramila1991}, and the microscopic theories developed shortly afterwards \cite{Jauho1993,Zheng1993,Kamenev1995,Flensberg1995}, established the basic result. For two clean Fermi-liquid layers the drag resistivity is proportional to $T^2$ and to $d^{-4}$, where $T$ is the temperature and $d$ is the interlayer separation, and it has a definite dependence on the carrier densities. This result has been used as a reference in later studies \cite{Rojo1999,Narozhny2016}. Deviations from the quadratic temperature dependence, from the separation dependence, or from the expected density dependence were attributed to additional mechanisms. These include phonon-mediated coupling \cite{Gramila1993}, plasmon enhancement \cite{Flensberg1994,Hill1997}, interlayer correlations at low densities \cite{Lilly1998,Pillarisetty2002}, and mesoscopic fluctuations \cite{Price2007}. In graphene double layers the drag near charge neutrality is determined by the coexistence of electrons and holes \cite{Kim2011,Gorbachev2012,Titov2013,Li2016}. In the diffusive regime of strongly disordered layers the drag resistivity acquires a logarithmic factor and the separation dependence weakens to the inverse square \cite{Kamenev1995}, and at the lowest temperatures the drag tends to saturate to a temperature-independent value determined by third-order processes \cite{Levchenko2008} before the onset of localization physics.

The drag resistivity is a linear-response coefficient. In a single layer the conductivity is one element of the matrix of thermoelectric coefficients, which relates the charge and heat currents to the electric field and the temperature gradient. In a double layer each element of this matrix has an interlayer counterpart, which relates the currents in one layer to the field and the temperature gradient in the other. The drag resistivity is determined by one of these interlayer coefficients. The other interlayer coefficients have been studied much less. The thermal drag, i.e.\ the transfer of a heat current or of a temperature gradient between the layers, was considered for mesoscopic conductors, quantum Hall edges, and in the hydrodynamic regime \cite{Song2012,Bhandari2018,Berdanier2019,BenAbdallah2019,Idrisov2022,Levchenko2022}. The related problem of near-field heat transfer between conductors was studied in Refs.~\cite{Polder1971,Mahan2017,Kamenev2023,Wise2021,Zverevich2023}. The thermoelectric drag is the electric field produced in a layer by a temperature gradient through the interlayer coupling. It was addressed theoretically only for strongly bound interlayer excitons \cite{Wu2014,Hu2020}. Experimentally, the counterflow Seebeck coefficient was measured together with the drag resistance in bilayer-graphene double layers \cite{Hu2017}. For the disordered two-dimensional electron gas (2DEG) the thermoelectric drag has not been calculated. This calculation is the first goal of the present work.

The second goal is methodological. Coulomb drag has been calculated with rate equations, the Boltzmann equation, the Kubo formula, the memory-function formalism, and hydrodynamic theory \cite{Apostolov2014,Mirlin2013,Holder2019,Zverevich2026}. The stochastic kinetic theory of Kogan and Shulman \cite{Kogan1969,Kogan1996} is widely used in the theory of mesoscopic noise and full counting statistics. It was applied to drag only recently \cite{Chen2015}. In this theory the Boltzmann equation contains Langevin sources, and their correlator is determined by the local occupation of the states. In this approach drag is the rectification in one layer of the fluctuating electric field created by the density fluctuations of the other layer. The approach extends to temperature gradients, because a temperature gradient creates a gradient of the noise intensity. In this paper we show how the Boltzmann-Langevin theory of Coulomb drag in disordered layers arises from the Keldysh formulation of the nonlinear sigma model \cite{Finkelstein1983,Kamenev1999,Kamenev2009,Kamenev2011}. The fluctuations of the matrix field around the saddle point are parametrized by a local, energy-resolved counting field. Integrating them out at Gaussian order gives the stochastic kinetic equation with the noise kernel of Kogan and Shulman. The Coulomb interaction is treated in the random-phase approximation (RPA) \cite{Bagrets2004,Gutman2005}. Two additional ingredients enter the theory. First, the standard sigma model is particle-hole symmetric, whereas drag and thermoelectric response require the energy dependence of the density of states and of the diffusion coefficient. The corresponding terms of the action were derived in Refs.~\cite{Schwiete2021,Schwiete2024,Jitu2024}. We find their contribution to the fluctuations. Second, the noise of a layer that carries a current differs from the equilibrium noise. Its spectrum is Doppler shifted by the drift of the density fluctuations. We derive this shift from the action. It determines the low-temperature behavior of the drag.

The theory reproduces the diffusive drag resistivity obtained by Kamenev and Oreg \cite{Kamenev1995}, with the particle-hole asymmetry factors made explicit.
We then apply it to the thermoelectric response. We consider a temperature gradient common to the two layers. This is the condition of a counterflow Seebeck measurement. It is also the state established by the interlayer heat exchange in a long sample \cite{Levchenko2022}. We find four interlayer contributions to the thermoelectric current of a layer. The first is due to the gradient of the noise of the other layer. The second appears because interlayer screening changes the rectification of the layer's own noise. The third and the fourth appear because the interlayer correlations add temperature-dependent terms to the density and to the single-particle energy of the layer. The individual terms contain $\ln(T_0/T)$, where $T_0$ is the characteristic temperature of the interlayer diffusive mode. The logarithms cancel in the sum, and the total coefficient is expressed through the interlayer part of the entropy. The resulting drag thermopower is linear in temperature. It is proportional to $1/k_Fl$ and to $1/\kappa d$, whereas the drag resistance is proportional to the squares of these parameters. Here $k_F$ is the Fermi momentum, $l$ is the mean free path, and $\kappa$ is the screening wave vector. Our calculation is done at the level of Gaussian fluctuations of the density. We discuss its relation to the diagrammatic theory of the interaction corrections to the thermopower \cite{Schwiete2024,Jitu2024} in Sec.~\ref{sec:kubo}. The thermodynamic contribution is related to the analysis of thermoelectric response in interacting systems by Cooper, Halperin, and Ruzin \cite{Cooper1997}. We discuss this relation in Sec.~\ref{sec:thermoterm}.

The paper is organized as follows. In Sec.~\ref{sec:framework} we derive the Boltzmann-Langevin equations from the sigma-model action. In Sec.~\ref{sec:drag} we calculate the drag resistivity. In Sec.~\ref{sec:thermo} we calculate the thermoelectric drag. Section~\ref{sec:summary} contains the summary and estimates. Throughout the paper $\hbar=k_B=1$, except in the final expressions for measurable quantities, Eqs.~\eqref{eq:KO}, \eqref{eq:SDclosed}, and \eqref{eq:ratio}, and in the estimates of Sec.~\ref{sec:summary}, where $\hbar$ and $k_B$ are restored.

\section{Technical framework}
\label{sec:framework}

\subsection{Nonlinear sigma model and the Gaussian fluctuation sector}
\label{sec:nlsm}

We consider a two-dimensional layer of carriers with charge $e$ (the sign of $e$ is that of the carriers), density $n$, spin-summed density of states per unit area $\nu$, diffusion coefficient $D$, and conductivity $\sigma=e^2\nu D$. The Thomas--Fermi screening wave vector is $\kappa=2\pi e^2\nu$. We assume a single parabolic band with one occupied subband and neglect the thickness of the layer. The carriers are scattered elastically by short-range impurities. We consider the diffusive regime, $T\tau\ll1$ and $l\ll d$, where $\tau$ is the elastic scattering time and $l$ is the mean free path. This regime is realized at low temperatures, where phonon scattering is frozen out, in conductors with low mobility. There is no tunneling between the layers. The electrostatic potential $\Phi$ enters through the potential energy $\phi=e\Phi$, and $\bE=-\grad\Phi$. Fluctuating quantities are described by their symmetrized correlators, $\langle A(\bq,\omega)B^*(\bq',\omega')\rangle=(2\pi)^3\delta(\bq-\bq')\delta(\omega-\omega')\langle AB^*\rangle_{\bq\omega}$, so that $\langle A(\br,t)B(\br,t)\rangle=\int\frac{\rmd^2q\,\rmd\omega}{(2\pi)^3}\langle AB^*\rangle_{\bq\omega}$.

The low-energy theory of a disordered layer is the Keldysh nonlinear sigma model \cite{Kamenev1999,Kamenev2009,Kamenev2011} for a matrix field $\hQ$ in Keldysh and energy (or time) space, constrained by $\hQ^2=1$,
\begin{equation}
iS[\hQ]=-\frac{\pi\nu_s}{4}\Tr\big\{D(\grad\hQ)^2+4i\hat\eps\hQ\big\},
\label{eq:nlsm}
\end{equation}
with $\nu_s=\nu/2$ the density of states per spin. We use the triangular Keldysh basis in which the saddle point of a layer with an arbitrary (possibly nonequilibrium) distribution function $F_\eps=1-2f_\eps$ is
\begin{equation}
\hQ_s=\Lam_F=\begin{pmatrix}1&2F\\0&-1\end{pmatrix},\qquad F=\tanh\frac{\eps}{2T}\ \ \text{in equilibrium}.
\end{equation}
The saddle-point equation of Eq.~\eqref{eq:nlsm} is the diffusion equation for $F_\eps(\br,t)$. Fluctuations around the saddle point that preserve the constraint are generated by the rotation
\begin{equation}
\hQ=e^{-iZ\sigma_x/2}\,\Lam_{F+\delta F}\,e^{iZ\sigma_x/2},
\label{eq:rotation}
\end{equation}
where $\sigma_x$ acts in Keldysh space and $Z_\eps(\br,t)$ is a real field, the local energy-resolved counting field, conjugate to the fluctuation $\delta F_\eps$ of the distribution function. To leading order in the gradient expansion the action is quadratic in $Z$ \cite{Gutman2005,Kamenev2011},
\begin{equation}
\begin{aligned}iS[F,Z]=&-\frac{i\nu_s}{2}\!\int\!Z\big[D\nabla^2F-\partial_tF\big]\\&-\frac{\nu_s}{4}\!\int\!D\,\big(1-F^2\big)(\grad Z)^2,\end{aligned}
\label{eq:SFZ}
\end{equation}
where $\int\equiv\int\rmd\br\,\rmd t\,\rmd\eps$ and, at finite frequency $\omega$ of the fluctuation, the kernel $1-F^2$ stands for $1-F_{\eps+\omega/2}F_{\eps-\omega/2}$. The gradient term of Eq.~\eqref{eq:nlsm} does not generate higher powers of $Z$. Non-Gaussian statistics arise only from the dependence of the kernel on $F$. This is the cascade mechanism of Nagaev \cite{Nagaev2002}. A Hubbard--Stratonovich decoupling of the term quadratic in $\grad Z$ with an auxiliary vector field, followed by the integration over $Z$, produces a functional delta function that enforces a stochastic kinetic equation,
\begin{equation}
\begin{aligned}
&\partial_tF_\eps-\grad\cdot\big(D\grad F_\eps+\delta\bj_\eps\big)=0,\\
&\langle\delta j^\alpha_\eps(\br,t)\delta j^\beta_{\eps'}(\br',t')\rangle\\&\qquad=\frac{2D}{\nu_s}\big(1-F_{\eps+\frac\omega2}F_{\eps-\frac\omega2}\big)\delta_{\alpha\beta}\delta_{\eps\eps'}\delta_{\br\br'}\delta_{tt'} .
\end{aligned}
\label{eq:BL}
\end{equation}
This is the Boltzmann-Langevin theory of a diffusive conductor \cite{Kogan1969,Nagaev1992,Nagaev1995,Gutman2005}. The Jacobian of the transformation is unity in the retarded discretization inherited from the Keldysh construction. In terms of the occupation $f=(1-F)/2$ and of spin-summed quantities we define the energy-resolved number current $\bJ_\eps=-\nu D\grad f_\eps+\delta\bJ_\eps$, the density $n=\nu\int\rmd\eps f_\eps$, and the total number current $\bar\bJ=\int\rmd\eps\,\bJ_\eps$. Summing the two spin channels, the Langevin sources have the correlators
\begin{align}
\langle\delta J^\alpha_\eps\delta J^\beta_{\eps'}\rangle_{\bq\omega}&=\delta_{\alpha\beta}\delta(\eps-\eps')\frac{\nu D}{2}\big(1-F_{\eps+\frac\omega2}F_{\eps-\frac\omega2}\big),\nonumber\\
\langle\delta\bar J^\alpha\delta\bar J^\beta\rangle_{\bq\omega}&=\delta_{\alpha\beta}\,\nu D\,\omega\coth\frac{\omega}{2T},
\label{eq:noise}
\end{align}
where we used $\int\rmd\eps[1-\tanh\frac{\eps+\omega/2}{2T}\tanh\frac{\eps-\omega/2}{2T}]=2\omega\coth\frac{\omega}{2T}$. The classical limit of the second line is the Nyquist value $2T\sigma/e^2$, and its quantum form is the equilibrium current-noise spectrum $\sigma\omega\coth(\omega/2T)/e^2$. The density fluctuation obeys the diffusion equation with a divergence source,
\begin{equation}
(\partial_t-D\nabla^2)\,\delta n=-\grad\cdot\delta\bar\bJ ,\qquad
\delta n^{\rm ext}(\bq,\omega)=\frac{-i\bq\cdot\delta\bar\bJ}{Dq^2-i\omega},
\label{eq:next}
\end{equation}
whence
\begin{equation}
\langle|\delta n^{\rm ext}|^2\rangle_{\bq\omega}=\frac{\nu Dq^2\,\omega\coth\frac{\omega}{2T}}{D^2q^4+\omega^2}=-\Im\chi(\bq,\omega)\coth\frac{\omega}{2T},
\label{eq:fdt}
\end{equation}
with $\chi(\bq,\omega)=-\nu Dq^2/(Dq^2-i\omega)$ the density response to the potential energy $\phi$. Equation~\eqref{eq:fdt} is the fluctuation-dissipation theorem. The superscript ``ext'' refers to the density fluctuation driven by the Langevin source alone, before the self-consistent Coulomb field is taken into account.

\subsection{Coulomb interaction}
\label{sec:coulomb}

A scalar potential enters the sigma model through the shift $\eps\to\eps+\phi$ of the energy argument. After a gauge transformation to the vector potential $\bA(t)=-\bE t$, a uniform electric field enters through the covariant derivative. In the Wigner representation, with $\eps$ the kinetic energy, the covariant derivative is
\begin{equation}
\gradE\equiv\grad+e\bE\,\partial_\eps ,
\label{eq:cov}
\end{equation}
acting on $\hQ_\eps(\br,t)$, and hence on $F_\eps$ and on $Z_\eps$. The identification of the time difference $(t-t')\hQ_{tt'}$ with $-i\partial_\eps$ acting on the central energy is exact, so that Eq.~\eqref{eq:cov} has no gradient corrections at linear order in $\bE$. The kinetic equation and its Langevin source become
\begin{equation}
\partial_t(\nu f_\eps)+\gradE\cdot\bJ_\eps=0,\qquad \bJ_\eps=-\nu D\gradE f_\eps+\delta\bJ_\eps ,
\label{eq:kin}
\end{equation}
which is the Usadel kinetic equation of a normal metal in an electric field; the divergence is taken in the $(\br,\eps)$ space, so that the particle number is conserved. In Eq.~\eqref{eq:kin} $\bE$ is the total field, external plus fluctuating. For the fluctuating part, $e\,\delta\bE=-\grad\delta\phi$, and $\delta\phi$ is the potential energy created by the density fluctuations of all layers,
\begin{equation}
\delta\phi_i=\sum_jU_{ij}\,\delta n_j,\quad U_{ii}=\frac{2\pi e^2}{q},\quad U_{12}=\frac{2\pi e^2}{q}e^{-qd},
\label{eq:U}
\end{equation}
where $d$ is the interlayer separation and, for simplicity, a uniform dielectric constant is absorbed into $e^2$. In the sigma model this step is the Gaussian integration over the classical and quantum components of the Coulomb field with the polarization operator of the saddle point, i.e.\ the random-phase approximation \cite{Kamenev1999}. This approximation describes the interaction in the density (singlet) channel with dynamical screening. The interaction in the triplet channel is short-ranged and is not changed by the second layer at the relevant momenta $q\lesssim1/d$. It contributes only to the properties of an isolated layer. In the absence of tunneling there is no exchange between the layers. Linearizing Eq.~\eqref{eq:kin} around the equilibrium occupation of a layer without dc field one obtains
\begin{equation}
\delta n_i=\delta n_i^{\rm ext}+\chi_i\,\delta\phi_i=\delta n_i^{\rm ext}+\chi_i\sum_jU_{ij}\delta n_j ,
\label{eq:rpa}
\end{equation}
so that $\delta\mathbf n=(1-\hchi\hU)^{-1}\delta\mathbf n^{\rm ext}$ in the layer index, and the screened interaction is
\begin{equation}
\hV=\hU(1-\hchi\hU)^{-1}=(\hU^{-1}-\hchi)^{-1} .
\label{eq:V}
\end{equation}
For identical layers in the regime $qd\ll1$, $\kappa d\gg1$, $\omega\ll\kappa Dq$ the interlayer element takes the form
\begin{equation}
V_{12}(q,\omega)=\frac{(Dq^2-i\omega)^2}{2\nu Dq^2(\Deff q^2-i\omega)},\quad \Deff=(1+\kappa d)D .
\label{eq:V12}
\end{equation}
The numerator comes from the diffusion poles of the two polarization functions. The denominator is the pole of the antisymmetric mode. In this mode the difference of the densities of the two layers relaxes with the diffusion coefficient $\Deff$, which is enhanced by the interlayer electric field. The density correlation matrix of the double layer is
\begin{equation}
\hC\equiv\langle\delta\mathbf n\,\delta\mathbf n^\dagger\rangle_{\bq\omega}=\hM\hN\hM^\dagger,\quad \hM=(1-\hchi\hU)^{-1}=1+\hchi\hV,
\label{eq:C}
\end{equation}
with $\hN={\rm diag}(N_1,N_2)$ the matrix of the bare noise, $N_i=-\Im\chi_i\coth(\omega/2T_i)$ in equilibrium at temperature $T_i$, and $\hM^\dagger\hU=\hV^*$. The same matrix structure appears in the Boltzmann-Langevin theory of drag in the ballistic regime \cite{Chen2015}, with the ballistic polarization functions.

\subsection{Particle-hole asymmetry: drift and rectification}
\label{sec:asymmetry}

Both drag and thermoelectricity require the energy dependence of the density of states and of the diffusion coefficient. In the sigma model this dependence is a nonuniversal correction to the action \eqref{eq:nlsm}, derived and analyzed in Refs. \cite{Schwiete2021,Schwiete2024,Jitu2024}. To first order in $D'\equiv\partial_\mu D$ their action reads
\begin{equation}
\begin{aligned}
iS&=-\frac{\pi\nu_s}{4}\Tr\big\{D(\gradE\hat X)^2+4i\hat\eps\hat X\big\}+iS_M,\\
\hat X&=\hQ+\frac{D'}{4i}(\gradE\hQ)^2,\\
iS_M&=\frac{i\pi\nu_s}{16}DD'\Tr\big\{\gradE^2\hQ(\gradE\hQ)^2\big\},
\end{aligned}
\label{eq:JS}
\end{equation}
together with the analogous terms generated by $\nu'\equiv\partial_\mu\nu$. In the kinetic equation these terms make the coefficients of Eq.~\eqref{eq:kin} energy dependent, $\nu(\eps)=\nu+\nu'(\eps-\mu)$ and $D(\eps)=D+D'(\eps-\mu)$. The term $4i\hat\eps\hat X$ generates the energy-dependent diffusion coefficient in the gradient term. The term $S_M$ is cubic in the fluctuation fields. We keep the first order in the asymmetry, $(\nu D)'\equiv\partial_\mu(\nu D)$, and let the layer carry a dc field $\bE$.

Integrating Eq.~\eqref{eq:kin} over energy with $f=f_0+\delta f$ gives the number current
\begin{equation}
\begin{aligned}\bar\bJ&=-D\grad\delta n+\bv\,\delta n+\nu De\,\delta\bE+\delta\bar\bJ,\\
\bv&\equiv\frac{e\bE(\nu D)'}{\nu}=\frac{1}{e}\frac{\partial\sigma}{\partial n}\bE ,\end{aligned}
\label{eq:Jbar}
\end{equation}
where the drift term originates from $-\int\rmd\eps\,\nu D\,e\bE\partial_\eps\delta f=e\bE(\nu D)'\int\rmd\eps\,\delta f$ and $\int\rmd\eps\,\delta f=\delta n/\nu$. Density fluctuations of a current-carrying diffusive layer are therefore convected with the velocity $\bv=(\partial\sigma/\partial n)\bE/e$, which coincides with the drift velocity of the carriers only for a Drude metal. The continuity equation becomes
\begin{equation}
(\partial_t-D\nabla^2+\bv\cdot\grad)\,\delta n=\nu D\nabla^2\delta\phi-\grad\cdot\delta\bar\bJ ,
\label{eq:drift}
\end{equation}
so that the response function of the driven layer is the equilibrium one evaluated at the Doppler-shifted frequency, $\chi(\bq,\omega)\to\chi(\bq,\Omega)$, $\Omega\equiv\omega-\bq\cdot\bv$, and $\delta n^{\rm ext}=-i\bq\cdot\delta\bar\bJ/(Dq^2-i\Omega)$.

The second-order term of the charge current $\bj=e\int\rmd\eps\,\bJ_\eps$ is
\begin{equation}
\langle\bj\rangle^{(2)}=-e^2\!\int\!\rmd\eps\,\nu D\,\langle\delta\bE\,\partial_\eps\delta f\rangle=\frac{\partial\sigma}{\partial n}\,\langle\delta\bE\,\delta n\rangle ,
\label{eq:rect}
\end{equation}
independently of the energy profile of $\delta f$, because $(\nu D)'$ is constant. Equation~\eqref{eq:rect} describes the rectification of the fluctuating field due to the particle-hole asymmetry. For $\delta n=\chi\delta\phi$ it gives $\langle\delta\bE\,\delta n\rangle\to-(\bq/e)\Im\chi\,|\delta\phi|^2$, which is the vertex of the drag theory \cite{Kamenev1995,Flensberg1995}.

\subsection{Noise of a current-carrying layer}
\label{sec:doppler}

We now consider the Langevin source of a layer that carries a dc current. In the frame moving with the density fluctuations the layer is in equilibrium. The fluctuation-dissipation relation therefore holds for the Doppler-shifted frequency $\Omega$. To first order in the drift, the ratio of the noise to the dissipative response is $\coth(\Omega/2T)$. The shift determines the low-temperature behavior of the drag. With the shifted thermal factor the drag current contains $\partial_\omega\coth(\omega/2T)\propto1/\sinh^2(\omega/2T)$. The frequency integral is then limited to $|\omega|\lesssim T$, and the drag resistivity is proportional to $T^2$. Without the shift the zero-point fluctuations would give a finite drag at $T=0$. For a classical noise kernel, $\omega\ll T$, the two forms coincide. They differ in the quantum part of the noise.

We now find which terms of the action \eqref{eq:JS} generate the shift. If the counting field $Z$ is taken independent of energy and the covariant derivative is applied to $F$ only, the quadratic action \eqref{eq:SFZ} acquires no dependence on $\bE$ at linear order, and one obtains the drift in the propagator with the unshifted thermal factor,
\begin{equation}
N^{\rm naive}=-\Im\chi(\bq,\Omega)\,\frac{\omega}{\Omega}\coth\frac{\omega}{2T} .
\label{eq:Nnaive}
\end{equation}
The terms responsible for the shift are the covariant derivative acting on the energy dependence of the counting field, $\gradE Z_\eps=\grad Z_\eps+e\bE\partial_\eps Z_\eps$, and the $D'$-dependent part of the classical density vertex generated by $\hat X$ in Eq.~\eqref{eq:JS}. We expanded the action \eqref{eq:JS} to second order in the fluctuation fields and to first order in $\bE D'$, keeping the energy dependence of all fields. The expansion was done for a constant density of states, $\nu'=0$. The result is a Gaussian theory of the Martin-Siggia-Rose type with energy-resolved fields. It is equivalent to the Boltzmann-Langevin equation with $D(\eps)$ and the drift operator $qe\bE(D\partial_\eps+\partial_\eps D)$. It contains one additional term, which is absent in the kinetic equation. In this term the counting field contributes to the classical density in proportion to $D'\bE$. The Keldysh density correlator $C$ and the retarded response $\chi$ of the driven layer are not obtained from the equilibrium functions by a Galilean transformation. Both contain the additional factor $1+2(\bq\cdot\bv)\,\omega(\omega^2-3D^2q^4)/(\omega^2+D^2q^4)^2$. This factor is due to the coupling of the density mode to the energy mode. It cancels in the ratio, which is Doppler shifted:
\begin{equation}
\frac{C(\bq,\omega)}{-\Im\chi(\bq,\omega)}=2\coth\frac{\omega-\bq\cdot\bv}{2T}+O(E^2),\qquad \bv=e\bE D' .
\label{eq:deltaB}
\end{equation}
Here $C$ is the Keldysh function, which is twice the symmetrized correlator of Eq.~\eqref{eq:C}, and $\bv=e\bE D'$ is the velocity of Eq.~\eqref{eq:Jbar} for $\nu'=0$. The cubic terms $S_M$ and the cross term of $D(\gradE\hat X)^2$ do not contribute at this order. As shown in Sec.~\ref{sec:drag}, the drag current depends on the driven layer only through this ratio.

Collecting the results, the Boltzmann--Langevin description of the double layer at the Gaussian level is
\begin{subequations}\label{eq:BLsystem}
\begin{align}
&(\partial_t-D_i\nabla^2+\bv_i\cdot\grad)\,\delta n_i=\nu_iD_i\nabla^2\delta\phi_i-\grad\cdot\delta\bar\bJ_i, \\
& \langle\bj_i\rangle=\sigma_i\bE_i+\frac{\partial\sigma_i}{\partial n_i}\langle\delta\bE_i\,\delta n_i\rangle, \\ 
&\langle\delta\bar J^\alpha_i\delta\bar J^\beta_j\rangle_{\bq\omega}=\delta_{ij}\delta_{\alpha\beta}\,\nu_iD_i\,\Omega_i\coth\frac{\Omega_i}{2T_i},\\
& \delta\phi_i=\sum_jU_{ij}\,\delta n_j,\qquad e\,\delta\bE_i=-\grad\delta\phi_i,\\
&\Omega_i=\omega-\bq\cdot\bv_i,\qquad \bv_i=\frac1e\frac{\partial\sigma_i}{\partial n_i}\bE_i.
\end{align}
\end{subequations}
The noise correlator is written to first order in $\bv_i$. It gives the ratio \eqref{eq:deltaB}.

The Boltzmann-Langevin equations contain, in general, additional Langevin sources due to intralayer inelastic collisions \cite{Kogan1969,Nagaev1995,Gutman2001,Bagrets2004,Pilgram2004}. They describe fluctuations of the collision integral. They are important when the electron-electron scattering length is comparable to the other length scales, and they determine the crossover to the hydrodynamic regime. We consider the diffusive limit and do not derive these sources. For the drag problem they were obtained in Ref.~\cite{Chen2015}. Equations \eqref{eq:BLsystem} are valid for nonidentical layers. We assume identical layers only in the asymptotic evaluation of the integrals.

\section{Coulomb drag as a benchmark}
\label{sec:drag}

\subsection{An identity for the rectified current}
\label{sec:identity}

Let layer 1 be driven ($\bv_1=\bv$) and layer 2 be passive ($\bv_2=0$), both at temperature $T$. From Eq.~\eqref{eq:rect} and $e\,\delta\bE_2=-\grad\delta\phi_2$,
\begin{equation}
\begin{aligned}\langle\bj_2\rangle^{(2)}&=\frac{\partial\sigma_2}{\partial n_2}\langle\delta\bE_2\delta n_2\rangle,\\
\langle\delta\bE_2\delta n_2\rangle&=\frac1e\!\int\!\frac{\rmd^2q\,\rmd\omega}{(2\pi)^3}\Re\big[i\bq(\hC\hU)_{22}\big],\end{aligned}
\label{eq:j2}
\end{equation}
with $\hC\hU=\hM\hN\hV^*$. Write the bare noise as $\hN=\frac i2(\hchi-\hchi^\dagger)\hat B$ with a real diagonal matrix $\hat B={\rm diag}(B_1,B_2)$ of thermal factors. This expression has two properties. (i) If $B_1=B_2=B$, then $\Re[i\bq(\hC\hU)_{22}]=0$ for arbitrary $\hchi$, in particular for the drifted $\chi_1(\bq,\Omega)$. Indeed, from $\hchi-\hchi^\dagger=[(1-\hchi^\dagger\hU)-(1-\hchi\hU)]\hU^{-1}$ one finds $\hM(\hchi-\hchi^\dagger)\hM^\dagger=\hU^{-1}(\hV-\hV^*)\hU^{-1}$, hence $(\hC\hU)_{22}=-B\sum_kU^{-1}_{2k}\Im V_{k2}$ is real. (ii) To first order in $\delta B_1=B_1-B$, using $M_{21}=\chi_2V_{21}$ and $(\hM^\dagger\hU)_{12}=V_{12}^*$,
\begin{equation}
\Re\big[i\bq(\hC\hU)_{22}\big]=\bq\,|V_{12}|^2\,\Im\chi_1\Im\chi_2\,\delta B_1 .
\label{eq:theorem}
\end{equation}
According to Eq.~\eqref{eq:theorem}, the drag current is determined only by the change of the thermal factor of the driven layer. The drift of the response function of the driven layer, the noise of the passive layer (the $V_{22}$ terms), and the change of the spectral part of $N_1$ do not contribute. From Eq.~\eqref{eq:deltaB},
\begin{equation}
\delta B_1=-(\bq\cdot\bv)\,\partial_\omega\coth\frac{\omega}{2T}=\frac{\bq\cdot\bv}{2T\sinh^2(\omega/2T)} .
\label{eq:dB}
\end{equation}
The same cancellation takes place in the ballistic regime \cite{Chen2015}.

\subsection{Drag resistivity}
\label{sec:rhoD}

Angular averaging, $\bq(\bq\cdot\bv)\to q^2\bv/2$, together with $\bv=(\partial\sigma_1/\partial n_1)\bE_1/e$, the open-circuit condition $\sigma_2\bE_2+\langle\bj_2\rangle^{(2)}=0$, and the definition $\rho_D=-E_2/j_1$, gives
\begin{equation}
\rho_D=\frac{(\partial\sigma_1/\partial n_1)(\partial\sigma_2/\partial n_2)}{4e^2T\sigma_1\sigma_2}\!\int\!\frac{\rmd^2q\,\rmd\omega}{(2\pi)^3}\frac{q^2|V_{12}|^2\Im\chi_1\Im\chi_2}{\sinh^2\frac{\omega}{2T}},
\label{eq:rhoD}
\end{equation}
with the frequency integral over the whole axis and $\Im\chi_i<0$ for $\omega>0$. Equation~\eqref{eq:rhoD} coincides with the general expression for the drag resistivity \cite{Jauho1993,Kamenev1995,Flensberg1995}. For Drude layers $(\partial\sigma/\partial n)/\sigma=1/n$. In the ballistic limit, with $\Im\chi=-\nu\omega/v_Fq$ and static screening, Eq.~\eqref{eq:rhoD} gives $\rho_D=(\hbar/e^2)(\pi^2\zeta(3)/16)(T/E_F)^2/[(\kappa d)^2(k_Fd)^2]$ \cite{Jauho1993}.

In the diffusive regime, with $\chi_i=-\nu Dq^2/(Dq^2-i\omega)$ and Eq.~\eqref{eq:V12}, the diffusion poles of the polarization functions cancel against the numerator of $V_{12}$,
\begin{equation}
q^2|V_{12}|^2\Im\chi_1\Im\chi_2=\frac{q^2\omega^2}{4(\Deff^2q^4+\omega^2)} ,
\label{eq:combo}
\end{equation}
which is independent of $\nu$, $D$, and $e^2$ separately. The momentum integral is logarithmic in the interval $(\omega/\Deff)^{1/2}<q<1/d$; above $1/d$ the interlayer interaction is cut off by $e^{-2qd}$. With $\int_{-\infty}^\infty\rmd\omega\,\omega^2/\sinh^2(\omega/2T)=8\pi^2T^3/3$ one obtains
\begin{equation}
\rho_D=\frac{T^2\ln(T_0/T)}{48\,e^2n^2\kappa^2d^2D^2}
=\frac{\hbar}{e^2}\,\frac{\pi^2}{12}\,\frac{T^2}{E_F^2}\,\frac{\ln(T_0/T)}{(\kappa d)^2(k_Fl)^2},
\label{eq:KO}
\end{equation}
where $T_0=\Deff/d^2\simeq D\kappa/d$, and the second form uses $nD=E_F(k_Fl)/2\pi$ for a parabolic band, $n=k_F^2/2\pi$, $D=v_Fl/2$. This is the result of Ref. \cite{Kamenev1995}. The momentum integral is evaluated with logarithmic accuracy, so that the argument of the logarithm is defined up to a numerical factor of order unity. The derivation uses three elements of Sec.~\ref{sec:framework}. The dynamically screened interaction \eqref{eq:V12} gives the momentum dependence of Eq.~\eqref{eq:combo} and the logarithm. The noise of the passive layer is required for Eq.~\eqref{eq:theorem}. The Doppler shift of the thermal factor gives the factor $1/\sinh^2(\omega/2T)$. In the present approach the third-order drag \cite{Levchenko2008} is due to the modulation of the noise kernel of one layer by the field of the other. It does not require particle-hole asymmetry. We do not consider it here.

\section{Thermoelectric drag}
\label{sec:thermo}

\subsection{Setting and mechanisms}
\label{sec:setting}

\begin{figure}[t]
\centering\includegraphics[width=\columnwidth]{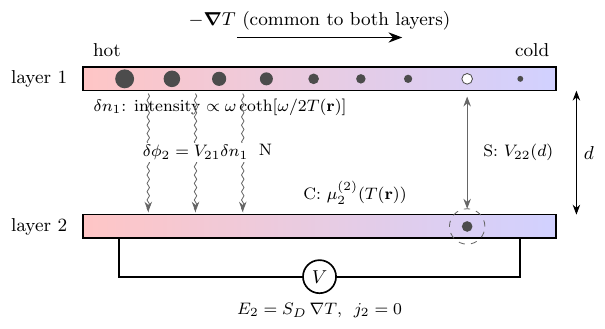}
\caption{Geometry and mechanisms of the thermoelectric drag. Both layers are subject to the same temperature gradient; layer 2 is kept at open circuit and develops the field $E_2=S_D\nabla T$ in addition to its intrinsic thermoelectric field. The noise intensity of layer 1 varies in space (dots); the gradient of the potential it creates in layer 2 is rectified by the particle--hole asymmetry of layer 2 (N). The rectification of the gradient of the own noise of layer 2 is modified by the screening due to layer 1 (S). The interlayer correlation part of the chemical potential of layer 2 varies with the local temperature and drives a diffusion current at fixed electrochemical potential (C). The interlayer correlation part of the single-particle energy of layer 2 gives an additional diffusion current, $\alpha_K$ (not shown). The term N is driven by the temperature gradient of layer 1. The other terms are driven by the temperature gradient of layer 2.}
\label{fig:setup}
\end{figure}

We consider the double layer in a temperature gradient common to both layers, $T(\br)=T+\br\cdot\grad T$, with uniform electrochemical potentials, and we ask for the current induced in layer 2 (Fig.~\ref{fig:setup}). A common gradient is realized in a counterflow Seebeck measurement, where both layers are coupled to the same substrate and heater \cite{Hu2017}. It is also established by the interlayer heat exchange in a long sample. This heat exchange is described by the same Langevin equations. With the two layers at different temperatures, $N_i=-\Im\chi_i\coth(\omega/2T_i)$, the power delivered to the carriers of layer 2 by the field of layer 1 is $P_{1\to2}=-\langle\bJ_2\cdot\grad(U_{12}n_1)\rangle$, and with Eq.~\eqref{eq:C} one finds
\begin{equation}
P_{1\to2}=\!\int\!\frac{\rmd^2q\,\rmd\omega}{(2\pi)^3}\omega|V_{12}|^2\Im\chi_1\Im\chi_2\big[\coth\frac{\omega}{2T_1}-\coth\frac{\omega}{2T_2}\big] .
\label{eq:nfht}
\end{equation}
This is the Coulomb near-field heat-transfer formula \cite{Polder1971,Mahan2017,Kamenev2023} with the diffusive polarization and screening of Sec.~\ref{sec:coulomb}. Its linearization defines the interlayer thermal conductance per unit area, $\varkappa_{\rm th}=\partial P_{1\to2}/\partial T_1$. With Eq.~\eqref{eq:combo} the momentum integral gives $\int\rmd^2q\,|V_{12}|^2\Im\chi_1\Im\chi_2/(2\pi)^2=|\omega|/32\Deff$, and the frequency integral $\int_0^\infty\rmd\omega\,\omega^3/\sinh^2(\omega/2T)=24\zeta(3)T^4$ yields
\begin{equation}
\varkappa_{\rm th}=\frac{3\zeta(3)}{8\pi}\,\frac{k_B(k_BT)^2}{\hbar^2\Deff} .
\label{eq:kth}
\end{equation}
In a sample longer than the healing length the temperature profiles of the two layers coincide \cite{Levchenko2022}, and in a common gradient the interlayer energy exchange vanishes to linear order. For two identical layers, each with the electronic thermal conductance $\kappa_e$, the temperature difference $\delta T$ between the layers obeys $\kappa_e\nabla^2\delta T=2\varkappa_{\rm th}\delta T$, so that the healing length is $\ell_h=(\kappa_e/2\varkappa_{\rm th})^{1/2}$. For the estimate of $\ell_h$ we use the Wiedemann-Franz law, $\kappa_e=L_0\sigma T$, where $L_0=(\pi^2/3)(k_B/e)^2$ is the Lorenz number. The interaction corrections to this law \cite{Schwiete2024,Jitu2024} are of relative order $\ln(D\kappa^2/T)/k_Fl$ and do not change the estimate. The Wiedemann-Franz law is not used in the calculation of the drag thermopower. For the parameters of Sec.~\ref{sec:summary} we find $\ell_h\simeq2\,\mu{\rm m}/\sqrt{T[{\rm K}]}$. In samples longer than $\ell_h$ the two layers have the same temperature profile, independently of which layer is heated. In a common gradient the interlayer heat transfer does not contribute to the thermoelectric response. If only one layer is heated, the temperature profiles have to be found from the heat-balance equations with the boundary conditions of the device.

The linear response of layer 2 is written as
\begin{equation}
\langle\bj_2\rangle=\sigma_2\bE_2+\sigma_D\bE_1-\big(\alpha_2+\alpha_D\big)\grad T ,
\label{eq:linresp}
\end{equation}
where $\alpha_2$ is the thermoelectric coefficient of layer 2 in isolation, consisting of the Mott term and of the intralayer interaction corrections \cite{Schwiete2024,Jitu2024}, $\alpha_D$ is the interlayer contribution, which vanishes when the layers are separated, $d\to\infty$, and $\sigma_D$ is the transconductivity, which is symmetric in the layer indices by the Onsager relation. Layer 1 obeys the same equation with the indices interchanged. Under open-circuit conditions in both layers, $\mathbf j_1=\mathbf j_2=0$, the two equations are solved for the fields; to first order in $\sigma_D/\sigma$ one finds $\mathbf E_1=S_1\boldsymbol\nabla T$ with $S_1$ the full open-circuit Seebeck coefficient of layer 1 in the double layer, and the feedback of $\mathbf E_2$ on layer 1 is of higher order. The term $\sigma_DS_1$ in the equation for layer 2 is the ordinary electrical drag driven by the thermoelectric field of layer 1; relative to $\alpha_D$ it is of order $(\rho_D/\rho)(S_1/S_D)=(\pi^2/6)(T/E_F)^2\ln(T_0/T)/\kappa d$ for identical Drude layers, see Eqs.~\eqref{eq:KO} and \eqref{eq:ratio}. This ratio is small for the parameters of Sec.~\ref{sec:summary}, and we neglect this term.
The measurable quantity is the drag contribution to the Seebeck coefficient of layer 2,
\begin{equation}
S_2=S_2^{(0)}+S_D,\qquad S_D=\frac{\alpha_D}{\sigma_2},
\label{eq:SDdef}
\end{equation}
which we call the drag thermopower. In this work we calculate the part of $\alpha_D$ that is due to Gaussian fluctuations of the density, i.e., the part described by the Boltzmann-Langevin equations \eqref{eq:BLsystem}. Other interlayer contributions are discussed in Sec.~\ref{sec:kubo}.

Within the Boltzmann--Langevin system \eqref{eq:BLsystem} the following effects of first order in $\grad T$ exist. (i) The thermoelectric field of layer 1, $E_1=S_1\nabla T$, acts on layer 2 through the ordinary drag; this is the $\sigma_DS_1$ term, of relative order $(T/E_F)^2$, and is negligible. (ii) The thermoelectric coefficient of layer 1 is modulated by its own density fluctuations, so that the density fluctuations of layer 1 acquire a thermal drift; this is second order in the particle-hole asymmetry and is dropped. (iii) The noise intensity of layer 1 depends on the local temperature, $K_\omega(T_1(\br))=\nu_1D_1\omega\coth[\omega/2T_1(\br)]$. The fluctuating field transmitted to layer 2 then has a spatial gradient. Its rectification in layer 2, Eq.~\eqref{eq:rect}, is first order in $\grad T$ and in $\partial\sigma_2/\partial n_2$. It does not require the asymmetry of layer 1. We call this contribution the transferred-noise term, $\alpha_N$. (iv) The noise of layer 2 itself has the same gradient, and its rectification in layer 2 is modified by the presence of layer 1 through the interlayer screening of $V_{22}$. The part of this rectification that vanishes as $d\to\infty$ is an interlayer contribution of the same order as (iii); we call it the screening term, $\alpha_S$. (v) The density of layer 2 at fixed chemical potential contains an interlayer correlation part which depends on temperature. At uniform electrochemical potential a temperature gradient therefore requires an internal electric field to keep the layer neutral. This field produces a drift current. We call this contribution the thermodynamic term, $\alpha_C$. It is of the same order as (iii) and (iv). It is analogous to the term of the Mott formula that is due to the energy dependence of the density of states. (vi) The diffusion coefficient depends on energy, so that the diffusion current of layer 2 contains the gradient of its single-particle energy. This energy has an interlayer correlation part, which depends on temperature. We call the corresponding contribution the kinetic-energy term, $\alpha_K$. It is analogous to the term of the Mott formula that is due to the energy dependence of the diffusion coefficient. The drag thermopower is thus
\begin{equation}
\alpha_D=\alpha_N+\alpha_S+\alpha_C+\alpha_K .
\label{eq:alphaD3}
\end{equation}
The four terms are derived in Secs.~\ref{sec:noiseterm}--\ref{sec:thermoterm}. For brevity we write the intermediate formulas for a constant density of states, $\nu'=0$, which is the case of a parabolic band in two dimensions; then $\partial\sigma/\partial n=e^2D'$. For $\nu'\neq0$ the term $\alpha_C$ acquires an additional part proportional to $\nu_2'$, and the sum of the four terms retains its form with the prefactor $\partial\sigma_2/\partial n_2=e^2(\nu_2D_2)'/\nu_2$. In each of them the temperature dependence enters through
\begin{equation}
\partial_TK_\omega=\frac{\nu D\,\omega^2}{2T^2\sinh^2\frac{\omega}{2T}},\qquad \partial_Tn_B(\omega)=\frac{\omega}{4T^2\sinh^2\frac{\omega}{2T}} .
\label{eq:dTK}
\end{equation}
These factors limit the frequency integrals to $|\omega|\lesssim T$. All terms therefore vanish at $T\to0$.

The four terms have different origins. The term $\alpha_N$ is due to the cross-correlation of the density fluctuations of the two layers. Its source is the Langevin noise of layer 1. It is proportional to the temperature gradient of layer 1 and vanishes if layer 1 has a uniform temperature. The term $\alpha_S$ is due to the fluctuations created in layer 2 by its own Langevin noise. Layer 1 enters this term only as a polarizable medium, which changes the screened intralayer interaction. This term is proportional to the temperature gradient of layer 2 and is present even if layer 1 has a uniform temperature. The terms $\alpha_C$ and $\alpha_K$ are due to the temperature dependence of the equilibrium interlayer correlations. They are also proportional to the temperature gradient of layer 2. The four terms are thus distinct with respect to the two temperature gradients. For a common gradient they are parts of one response of Gaussian density fluctuations, and their sum has a simple thermodynamic form, which we derive in Sec.~\ref{sec:closed}.

\subsection{Transferred-noise term}
\label{sec:noiseterm}

Let the Langevin source of layer $i$ be local, with the intensity $K_\omega(T_i(\br))$, and let $\delta n^{\rm ext}_i(\bq,\omega)=G(\bq,\omega)(-i\bq\cdot\delta\bar\bJ_i)$ with $G=(Dq^2-i\omega)^{-1}$. For $T_i(\br)=T+\br\cdot\grad T$ the source correlator is no longer diagonal in momentum,
\begin{equation}
\begin{aligned}&\langle\delta\bar J^\alpha_i(\bq,\omega)\delta\bar J^{\beta*}_i(\bq',\omega')\rangle=(2\pi)^3\delta(\omega-\omega')\delta_{\alpha\beta}\\&\qquad\times\big[K_\omega\delta(\bk)+i\,\partial_TK_\omega\,\grad T\cdot\partial_{\bk}\delta(\bk)\big],\end{aligned}
\label{eq:gradnoise}
\end{equation}
with $\bk=\bq-\bq'$, as follows from $\int\rmd\br\,e^{-i\bk\cdot\br}(\br\cdot\grad T)=i\grad T\cdot\partial_{\bk}(2\pi)^2\delta(\bk)$. In the random-phase approximation the density and the potential energy of layer $j$ generated by this source are $\delta n_j=A\,\delta n^{\rm ext}_i$ and $\delta\phi_j=B\,\delta n^{\rm ext}_i$ with
\begin{equation}
A=\delta_{ij}+\chi_jV_{ji},\qquad B=V_{ji} .
\label{eq:AB}
\end{equation}
The rectified current \eqref{eq:rect} requires the equal-point correlator of $\delta n_j$ and $\grad\delta\phi_j$. Writing $\grad\delta\phi_j(\mathbf R)=\int e^{-i\bq'\cdot\mathbf R+i\omega't}(-i\bq')\delta\phi_j^*(\bq',\omega')$ and using Eq.~\eqref{eq:gradnoise},
\begin{equation}
\begin{aligned}
&\langle\delta n_j\grad\delta\phi_j\rangle(\mathbf R)=\!\int\!\frac{\rmd^2q\,\rmd^2q'\,\rmd\omega}{(2\pi)^3}e^{i\bk\cdot\mathbf R}(-i\bq')f(\bq)h(\bq')\\
&\quad\times(\bq\cdot\bq')\big[K_\omega\delta(\bk)+i\,\partial_TK_\omega\,\grad T\cdot\partial_{\bk}\delta(\bk)\big],
\end{aligned}
\end{equation}
where $f=AG$ and $h=B^*G^*$. The term with $\delta(\bk)$ is odd in $\bq$ and vanishes. In the second term we integrate by parts in $\bk$ at fixed $\bar\bq=(\bq+\bq')/2$, using $\partial_{k^\gamma}q^\alpha=\delta_{\alpha\gamma}/2=-\partial_{k^\gamma}q'^\alpha$; the term proportional to $\mathbf R$ is odd in $\bar\bq$ and drops out, and after angular averaging, $\bar q^\alpha\bar q^\gamma\to q^2\delta_{\alpha\gamma}/2$ and $\partial_\gamma f=f'(q)\bar q^\gamma/q$, one obtains the general formula
\begin{equation}
\langle\delta n_j\grad\delta\phi_j\rangle=\grad T\!\int\!\frac{\rmd^2q\,\rmd\omega}{(2\pi)^3}\,\partial_TK_\omega\Big[\frac{q^2}{2}fh-\frac{q^3}{4}\big(hf'-fh'\big)\Big],
\label{eq:directgen}
\end{equation}
with $hf'-fh'=|G|^2[B^*A'-AB^{*\prime}]+2ifh\,\partial_q\arg G$, the prime denoting $\partial_q$. Equation~\eqref{eq:directgen} replaces Eq.~\eqref{eq:j2} for a noise gradient. It contains the derivatives of the transfer functions with respect to $q$ instead of the explicit factor of $\bq$.

For the transferred-noise term, $i=1$ and $j=2$, one has $B^*A'-AB^{*\prime}=|V_{12}|^2[\chi_2'+2i\chi_2\partial_q\arg V_{12}]$, $fh=\chi_2|V_{12}|^2|G|^2$, and $K_\omega q^2|G|^2=-\Im\chi_1\coth(\omega/2T)$. With $\langle\bj_2\rangle^{(2)}=-(\partial\sigma_2/\partial n_2)e^{-1}\langle\delta n_2\grad\delta\phi_2\rangle$ and $\partial_T\coth(\omega/2T)=\omega/2T^2\sinh^2(\omega/2T)$ the result is
\begin{equation}
\begin{aligned}
\alpha_N&=-\frac{\partial\sigma_2/\partial n_2}{4eT^2}\!\int\!\frac{\rmd^2q\,\rmd\omega}{(2\pi)^3}\frac{\omega\,\Im\chi_1|V_{12}|^2}{\sinh^2(\omega/2T)}\\
&\times\Big[\Re\chi_2-\frac q2\partial_q\Re\chi_2+q\Im\chi_2\,\partial_q\arg(V_{12}G)\Big].
\end{aligned}
\label{eq:alphaN}
\end{equation}
The first term in the square bracket is the reactive response of layer 2 to the gradient of the transmitted noise. The second is due to the momentum dependence of this response. The third is due to the retardation of the interlayer mode. It contains the momentum derivative of the phase of the transfer function. For diffusive layers with Eq.~\eqref{eq:V12} the bracket becomes $(\nu Dq^4/|b|^2)[-D+2\Deff\omega^2/|c|^2]$ with $b=Dq^2-i\omega$ and $c=\Deff q^2-i\omega$, the momentum integral gives $\int\rmd^2q\,\omega\Im\chi_1|V_{12}|^2[\cdots]/(2\pi)^2=(\omega^2/16\pi\Deff)[(D/\Deff)\ln(\Deff/|\omega|d^2)-1]$, and the frequency integral yields, for $\kappa d\gg1$ and $T\ll T_0=\Deff/d^2$,
\begin{equation}
\alpha_N=\frac{\partial\sigma_2/\partial n_2}{e}\,\frac{T}{48\Deff}\Big[1-\frac{\ln(T_0/T)}{\kappa d}+\dots\Big] .
\label{eq:alphaNasym}
\end{equation}
The leading term comes from the retardation of the interlayer diffusive mode in the region $\Deff q^2\sim\omega\sim T$, and the logarithmic correction from the reactive term. Unlike the drag resistivity \eqref{eq:KO}, the leading term has no logarithm and is first order in $1/\kappa d$. The reason is that the kernel contains one power of $q$ less than the momentum-transfer kernel.

For a single layer, $i=j$, Eq.~\eqref{eq:directgen} gives a contribution to $\alpha_2$ in Eq.~\eqref{eq:linresp}. Using $A=1+\chi V$, $B=V$, and $1+\chi V=(q/2\pi e^2)V$, we find $\alpha^{\rm fl}\simeq(\partial\sigma/\partial n)T/(12eD)$. This term comes from momenta $q\sim\kappa$ and has no logarithm. It is smaller than the Mott term by a factor of order $1/\nu D$. It is subtracted in the definition of the screening term below.

\subsection{Screening term}
\label{sec:screenterm}

The rectification in layer 2 of the gradient of its own noise is given by Eq.~\eqref{eq:directgen} with $i=j=2$, $A=1+\chi_2V_{22}$, $B=V_{22}$, where $V_{22}$ is the diagonal element of the bilayer screened interaction \eqref{eq:V}. Denoting the square bracket of Eq.~\eqref{eq:directgen} by $\mathcal B(q,\omega)=\frac{q^2}{2}fh-\frac{q^3}{4}(hf'-fh')$, the screening term is the difference between this quantity and its single-layer value,
\begin{equation}
\alpha_S=\frac{\partial\sigma_2/\partial n_2}{e}\!\int\!\frac{\rmd^2q\,\rmd\omega}{(2\pi)^3}\partial_TK_\omega\,\Re\big[\mathcal B(q,\omega)\big]\Big|_{\rm single}^{\rm bilayer} .
\label{eq:alphaS}
\end{equation}
It vanishes as $d\to\infty$, comes from momenta $q\lesssim1/d$, and is of the same order as $\alpha_N$. To evaluate it in closed form we use, for identical layers, the decomposition of the bilayer response into the symmetric and antisymmetric channels, $U_\pm=u(1\pm e^{-x})$ with $u=2\pi e^2/q$ and $x\equiv qd$,
\begin{equation}
1+\chi V_{22}=\frac12\sum_\pm\frac{1}{1-U_\pm\chi},\qquad V_{22}=\frac12\sum_\pm\frac{U_\pm}{1-U_\pm\chi},
\label{eq:channels}
\end{equation}
and
\begin{equation}
1-U_\pm\chi=\frac{\Gamma_\pm-i\omega}{Dq^2-i\omega},\qquad \Gamma_\pm=Dq^2+\kappa Dq\,(1\pm e^{-x}),
\label{eq:modes}
\end{equation}
with $\Gamma_s=Dq^2+\kappa Dq$ the corresponding single-layer rate. The thermal factor \eqref{eq:dTK} restricts $\omega\lesssim T$ and the interlayer kernels restrict $q\lesssim1/d\ll\kappa$; in this range $\omega\ll\kappa Dq$ except for $q\lesssim T/\kappa D$, a region of weight $O(T/T_0)$. The symmetric rate $\Gamma_+\simeq2\kappa Dq$ and the single-layer rate $\Gamma_s\simeq\kappa Dq$ are therefore always large compared with $T$, whereas the antisymmetric rate $\Gamma_-\simeq\kappa Dd\,q^2=(\Deff-D)q^2$ for $x\ll1$ crosses $T$ at $q_*\simeq(T/\Deff)^{1/2}$, i.e.\ at $x_*\simeq(T/T_0)^{1/2}\ll1$. Each integral thus separates into a region I, $q\sim q_*$, in which the frequency dependence of the antisymmetric mode matters and everything else is static, and a region II, $q_*\ll q\lesssim1/d$, in which all modes are static and the full dependence on $x$ matters; the two overlap for $q_*\ll q\ll1/d$, where the matching variable is $y\equiv\Gamma_-/T=(T_0/T)x^2$. The error of the construction is $O(x_*)+O(T/T_0)$.

In this ``unitary'' regime the functions of Eq.~\eqref{eq:alphaS} are
\begin{equation}
\begin{aligned}
f&=\tfrac12(a+\beta),\qquad h=\tfrac12(\gamma+\rho\beta^*),\\
a&=\frac{1}{\kappa Dq(1+e^{-x})},\qquad \beta=\frac{1}{\Gamma_--i\omega},\\ \gamma&=\frac{1}{\nu Dq^2},\qquad \rho=\frac{\kappa(1-e^{-x})}{\nu q},
\end{aligned}
\label{eq:fh}
\end{equation}
and $f_s=1/\kappa Dq$, $h_s=\gamma$ for a single layer, whose bracket is $1/4\kappa\nu D^2q$. In region II, $\beta\to1/\Gamma_-$, one finds $f\to1/\kappa Dq(1-e^{-2x})$ while $h\to\gamma$ as in a single layer, and the bilayer-minus-single-layer bracket is a total derivative,
\begin{equation}
\begin{aligned}\Delta_{\rm II}(q)&=\frac{e^{-2x}}{4\kappa\nu D^2q}\Big[\frac{1}{1-e^{-2x}}+\frac{2x}{(1-e^{-2x})^2}\Big]\\
&=\frac{1}{4\kappa\nu D^2q}\frac{\rmd}{\rmd x}\Big[\ln(1-e^{-2x})-\frac{x}{e^{2x}-1}\Big].\end{aligned}
\label{eq:DII}
\end{equation}
With $\int\frac{\rmd\omega}{2\pi}\partial_TK_\omega=\frac{2\pi}{3}\nu DT$ the region-II contribution is
\begin{equation}
\alpha_S^{\rm II}=\frac{2\pi\nu DT}{3}\!\int_{q_*}^\infty\!\frac{q\,\rmd q}{2\pi}\Delta_{\rm II}
=\frac{T}{12\kappa Dd}\Big[\ln\frac{1}{2x_*}+\frac12+O(x_*)\Big]
\label{eq:SII}
\end{equation}
per unit $(\partial\sigma_2/\partial n_2)/e$. In region I the term $a=O(x)\beta$ is dropped, $\rho\to\kappa d/\nu$, $\Gamma_-\to\kappa Ddq^2$, and the bracket reduces to
\begin{equation}
\Delta_{\rm I}(q,\omega)=\frac{1}{4\nu D}\frac{\Gamma_-^3}{(\Gamma_-^2+\omega^2)^2},
\label{eq:DI}
\end{equation}
which matches $\Delta_{\rm II}$ at $x\to0$, $\omega\to0$. With $q\,\rmd q=T\rmd y/2\kappa Dd$ and $\omega=Tu$ one obtains
\begin{equation}
\alpha_S^{\rm I}=\frac{T}{24\kappa Dd}\!\int_0^{y_*}\!\rmd y\,\varrho(y),\quad
\varrho(y)=\frac{3}{4\pi^2}\!\int_{-\infty}^\infty\!\frac{\rmd u\,w(u)\,y^3}{(y^2+u^2)^2},
\label{eq:rho}
\end{equation}
where $w(u)=u^2/2\sinh^2(u/2)$, $\int w=4\pi^2/3$, so that $\varrho(y)\to1/y$ for $y\to\infty$. Using $\int_0^Yy^3\rmd y/(y^2+u^2)^2=\ln(Y/|u|)-\frac12+O(u^2/Y^2)$,
\begin{equation}
\begin{aligned}\int_0^Y\!\rmd y\,\varrho(y)&=\ln Y+C_\varrho,\\ C_\varrho&=-\frac12-\frac{3}{4\pi^2}\!\int_{-\infty}^\infty\!\rmd u\,w(u)\ln|u| ,\end{aligned}
\label{eq:Crho}
\end{equation}
and the remaining integral follows from the Mellin transform $\int_0^\infty u^{s-1}\rmd u/\sinh^2(u/2)=4\Gamma(s)\zeta(s-1)$, differentiated at $s=3$:
\begin{equation}
\int_0^\infty\!\frac{u^2\ln u\,\rmd u}{\sinh^2(u/2)}=\frac{2\pi^2}{3}\big[3+2\ln2\pi-24\ln A\big]\simeq4.643 ,
\label{eq:mellin}
\end{equation}
where $A\simeq1.2824$ is the Glaisher constant, $\ln A=1/12-\zeta'(-1)$. This gives $C_\varrho=-2-\ln2\pi+12\ln A\simeq-0.853$. Adding Eqs.~\eqref{eq:SII} and \eqref{eq:rho} with $\ln y_*=\ln(T_0/T)+2\ln x_*$, the matching scale cancels and, with $\kappa Dd\to\Deff$,
\begin{equation}
\begin{aligned}\alpha_S&=+\frac{\partial\sigma_2/\partial n_2}{e}\,\frac{T}{24\Deff}\Big[\ln\frac{T_0}{T}-c_S\Big],\\
c_S&=1+\ln8\pi-12\ln A\simeq1.239 .\end{aligned}
\label{eq:alphaSclosed}
\end{equation}
The screening term has the sign of $(\partial\sigma_2/\partial n_2)/e$. At low temperatures it exceeds the transferred-noise term by the factor $\ln(T_0/T)$. The logarithm is due to the thermally excited antisymmetric diffusive modes with $q_*<q<1/d$.

\subsection{Thermodynamic terms}
\label{sec:thermoterm}

At fixed chemical potential $\mu_2$ the density of layer 2 contains an interlayer correlation part, $n_2^{(2)}=-\partial\Omega_{12}/\partial\mu_2$, where $\Omega_{12}$ is the interlayer part of the thermodynamic potential per unit area. In the random-phase approximation
\begin{equation}
\begin{aligned}\Omega_{12}&=\frac T2\sum_{\omega_n}\!\int\!\frac{\rmd^2q}{(2\pi)^2}\ln\big[1-W(q,i\omega_n)\big],\\
W&=\frac{U_{12}^2\chi_1\chi_2}{(1-U_{11}\chi_1)(1-U_{22}\chi_2)},\end{aligned}
\label{eq:Omega12}
\end{equation}
where the polarizations are taken at the Matsubara frequencies, $\chi(q,i\omega_n)=-\nu Dq^2/(Dq^2+|\omega_n|)$. In the transport setting of Sec.~\ref{sec:setting} the electrochemical potential $\xi_2=\mu_2+e\Phi$ is uniform, the layer is neutral (its density is fixed by the gates), and the temperature varies in space. The correlation part of the chemical potential, $\mu_2^{(2)}(n_2,T)=-n_2^{(2)}(\mu_2,T)/\nu_2$, then varies in space, and a uniform $\xi_2$ requires an internal field $e\bE=\grad\mu_2^{(2)}(T(\br))$. This field drives the current $\sigma_2\bE=-eD_2\grad n_2^{(2)}$, which is the same mechanism that produces the density-of-states term of the Mott formula. Its coefficient is
\begin{equation}
\alpha_C=eD_2\,\partial_Tn_2^{(2)}\big|_{\mu_2}=-eD_2\,\partial_T\partial_{\mu_2}\Omega_{12} .
\label{eq:alphaC}
\end{equation}
Since $\Omega_{12}$ depends on $\mu_2$ only through $\chi_2$, and $\partial_{\mu_2}\chi_2=D_2'\partial_D\chi_2$ for a constant density of states, the term is first order in the asymmetry of layer 2, as are $\alpha_N$ and $\alpha_S$. The thermal part of the Matsubara sum is extracted with the identity $T\sum_ng(|\omega_n|)=\int\frac{\rmd\omega}{2\pi}g(|\omega|)+\frac2\pi\int_0^\infty\rmd\omega\,n_B(\omega)\Im g^R(\omega)$, where $g^R$ is the analytic continuation $|\omega_n|\to-i\omega$; the first term is temperature independent and does not contribute. With $\partial_D\chi^R=i\nu q^2\omega/(Dq^2-i\omega)^2$ one obtains the spectral representation
\begin{equation}
\begin{aligned}\alpha_C=&-\frac{eD_2D_2'}{\pi}\!\int\!\frac{\rmd^2q}{(2\pi)^2}\!\int_0^\infty\!\rmd\omega\,\partial_Tn_B\\
&\times\Im\bigg[\frac{-\partial_D\chi_2^R\,U_{12}^2\chi_1^R}{(1-U_{22}\chi_2^R)\det(1-\hU\hchi^R)}\bigg],\end{aligned}
\label{eq:alphaCrf}
\end{equation}
with $\partial_Tn_B$ from Eq.~\eqref{eq:dTK}. It carries the same thermal factor as $\alpha_N$ and $\alpha_S$ and vanishes at $T\to0$.

For identical layers the logarithm in Eq.~\eqref{eq:Omega12} decomposes into the channels of Eq.~\eqref{eq:modes}, $\ln(1-W)=\sum_\pm\ln(1-U_\pm\chi)-2\ln(1-U_s\chi)$, the denominators $Dq^2-i\omega$ cancel, and the thermal part of the interlayer thermodynamic potential is
\begin{equation}
\begin{aligned}\Omega_{12}^{\rm th}=&\frac1\pi\!\int\!\frac{\rmd^2q}{(2\pi)^2}\!\int_0^\infty\!\rmd\omega\,n_B(\omega)\\&\times\Big[2\arctan\frac{\omega}{\Gamma_s}-\arctan\frac{\omega}{\Gamma_+}-\arctan\frac{\omega}{\Gamma_-}\Big] .\end{aligned}
\label{eq:Omegamodes}
\end{equation}
This is the free energy of overdamped modes. The symmetric and antisymmetric modes of the double layer enter with the weight $1/2$ each, and the contribution of the two isolated layers is subtracted. For identical layers $\partial_{D_2}\Omega_{12}=\frac12\rmd\Omega_{12}/\rmd D$, and $\partial_D\Gamma=\Gamma/D$ for every rate, so that
\begin{equation}
\begin{aligned}\alpha_C=&-\frac{eD_2'}{2\pi}\!\int\!\frac{\rmd^2q}{(2\pi)^2}\!\int_0^\infty\!\rmd\omega\,\partial_Tn_B\\&\times\Big[\frac{\omega\Gamma_+}{\Gamma_+^2+\omega^2}+\frac{\omega\Gamma_-}{\Gamma_-^2+\omega^2}-\frac{2\omega\Gamma_s}{\Gamma_s^2+\omega^2}\Big].\end{aligned}
\label{eq:Cmodes}
\end{equation}
The evaluation proceeds as in Sec.~\ref{sec:screenterm}. In region II all three modes are static, $\omega\Gamma/(\Gamma^2+\omega^2)\to\omega/\Gamma$, $\int_0^\infty\rmd\omega\,\omega\,\partial_Tn_B=\pi^2T/3$, and $\sum_\pm\Gamma_\pm^{-1}-2\Gamma_s^{-1}=(2/\kappa Dq)e^{-2x}/(1-e^{-2x})$, so that, per unit $eD_2'$,
\begin{equation}
\alpha_C^{\rm II}=-\frac{T}{6\kappa Dd}\!\int_{x_*}^\infty\!\frac{\rmd x}{e^{2x}-1}=-\frac{T}{12\kappa Dd}\Big[\ln\frac{1}{2x_*}+O(x_*)\Big].
\label{eq:CII}
\end{equation}
In region I only the antisymmetric mode is dynamic,
\begin{equation}
\begin{aligned}\alpha_C^{\rm I}&=-\frac{T}{24\kappa Dd}\,\frac{3}{2\pi^2}\!\int_0^{y_*}\!\rmd y\!\int_0^\infty\!\rmd u\,w(u)\frac{y}{y^2+u^2}\\
&=-\frac{T}{24\kappa Dd}\Big[\ln y_*-\frac{3}{2\pi^2}\!\int_0^\infty\!\rmd u\,w(u)\ln u\Big],\end{aligned}
\label{eq:CI}
\end{equation}
and with the integral \eqref{eq:mellin}
\begin{equation}
\begin{aligned}\alpha_C&=-\frac{\partial\sigma_2/\partial n_2}{e}\,\frac{T}{24\Deff}\Big[\ln\frac{T_0}{T}-c_C\Big],\\
c_C&=\frac32+\ln8\pi-12\ln A\simeq1.739 .\end{aligned}
\label{eq:alphaCclosed}
\end{equation}
The thermodynamic term has the sign opposite to that of the screening term and the same logarithm. Here the logarithm is due to the contribution of the thermally excited antisymmetric modes to the interlayer correlation energy.

We now turn to the kinetic-energy term. For $D(\eps)=D+D'(\eps-\mu)$ and constant $\nu$ the average of the diffusion current in Eq.~\eqref{eq:kin} is
\begin{equation}
-e\!\int\!\rmd\eps\,\nu D(\eps)\grad\langle f_\eps\rangle=-eD_2\grad\langle n_2\rangle-eD_2'\grad\langle K_2\rangle ,
\label{eq:diffcur}
\end{equation}
where $K_2=\nu\int\rmd\eps\,(\eps-\mu)f_\eps$ is the single-particle energy of layer 2 per unit area, counted from the chemical potential. For free carriers $\partial_T\langle K_2\rangle=\pi^2\nu T/3$, and the second term of Eq.~\eqref{eq:diffcur} gives the Mott coefficient. The first term contains the correlation part of the density and leads to $\alpha_C$, as discussed above. The interlayer correlation part of $\langle K_2\rangle$ gives
\begin{equation}
\alpha_K=eD_2'\,\partial_T\langle K_2\rangle_{12},\qquad \langle K_2\rangle_{12}=\big(D_2\partial_{D_2}-\nu_2\partial_{\nu_2}\big)\Omega_{12} .
\label{eq:alphaK}
\end{equation}
The second relation follows from the scaling of the single-particle Hamiltonian of layer 2, $H_2-\mu_2N_2\to\lambda(H_2-\mu_2N_2)$. Under this scaling $\nu_2\to\nu_2/\lambda$ and $D_2\to\lambda D_2$, and $\langle K_2\rangle_{12}=\partial\Omega_{12}/\partial\lambda$ at $\lambda=1$. With Eq.~\eqref{eq:Omegamodes}, $D\partial_D\Gamma=\Gamma$, and $\nu\partial_\nu\Gamma=\Gamma-Dq^2$ we find for identical layers
\begin{equation}
\begin{aligned}
\alpha_K=&\frac{eD_2'}{2\pi}\!\int\!\frac{\rmd^2q}{(2\pi)^2}\!\int_0^\infty\!\rmd\omega\,\partial_Tn_B\\&\times\Big[\frac{\omega Dq^2}{\Gamma_+^2+\omega^2}+\frac{\omega Dq^2}{\Gamma_-^2+\omega^2}-\frac{2\omega Dq^2}{\Gamma_s^2+\omega^2}\Big].\end{aligned}
\label{eq:Kmodes}
\end{equation}
The main contribution comes from the antisymmetric mode at $q\ll1/d$, where $Dq^2=(D/\Deff)\Gamma_-$. Comparing with Eq.~\eqref{eq:Cmodes} we find, with logarithmic accuracy,
\begin{equation}
\alpha_K=\frac{\partial\sigma_2/\partial n_2}{e}\,\frac{T}{24\Deff}\,\frac{\ln(T_0/T)}{\kappa d} .
\label{eq:alphaKasym}
\end{equation}
This term is smaller than $\alpha_S$ and $\alpha_C$ by the factor $1/\kappa d$. It is of the same order as the logarithmic correction in Eq.~\eqref{eq:alphaNasym}. The two thermodynamic terms combine into
\begin{equation}
\alpha_C+\alpha_K=\frac{1}{e}\frac{\partial\sigma_2}{\partial n_2}\,\nu_2\frac{\partial s_{12}}{\partial\nu_2},\qquad s_{12}=-\frac{\partial\Omega_{12}}{\partial T} ,
\label{eq:CplusK}
\end{equation}
where $s_{12}$ is the interlayer part of the entropy per unit area. Equation~\eqref{eq:CplusK} is written in the form that holds also for $\nu'\neq0$. In that case Eq.~\eqref{eq:diffcur} and $\alpha_K$ of Eq.~\eqref{eq:alphaK} are unchanged, whereas the derivative $\partial_{\mu_2}$ in Eq.~\eqref{eq:alphaC} acts on both $D_2$ and $\nu_2$, so that $\alpha_C+\alpha_K=-e(\nu_2D_2)'\,\partial_T\partial_{\nu_2}\Omega_{12}$.

Thermodynamic contributions to thermoelectric coefficients were analyzed by Cooper, Halperin, and Ruzin \cite{Cooper1997}. They showed that the Onsager relations apply to transport currents. In an interacting system the heat current is the energy current minus the electrochemical potential times the particle current, and the energy current includes the flux of the interaction energy. In a clean interacting system the Seebeck coefficient is thermodynamic, $S=-s/en$, where $s$ is the entropy density. The terms $\alpha_C$ and $\alpha_K$ have the same origin. They are due to the temperature dependence of the interaction contributions to the chemical potential and to the energy of the layer. The corresponding contribution to the Peltier coefficient is the flux of the interlayer interaction energy. The result of Sec.~\ref{sec:closed}, in which the total coefficient is expressed through the interlayer entropy, agrees with this picture. The interlayer heat current of a double layer that carries a current contains a non-transport part due to zero-point fluctuations. This part has to be subtracted. The equilibrium prescription of Ref.~\cite{Cooper1997} does not apply directly to this case. We return to this point at the end of Sec.~\ref{sec:closed}.

\subsection{Closed form of the drag thermopower}
\label{sec:closed}

The constants $c_S$ and $c_C$ differ by $1/2$, and the logarithms in Eqs.~\eqref{eq:alphaSclosed} and \eqref{eq:alphaCclosed} cancel. This can be shown without evaluating the constants. In region II the static kernels of $\alpha_S$ and $\alpha_C$ add to
\begin{equation}
\frac{T}{12\kappa Dd}\Big[\frac{2xe^{2x}}{(e^{2x}-1)^2}-\frac{1}{e^{2x}-1}\Big]=-\frac{T}{12\kappa Dd}\frac{\rmd}{\rmd x}\frac{x}{e^{2x}-1},
\label{eq:sumII}
\end{equation}
which is finite at $x\to0$, the $1/x$ singularities that generate the logarithms having cancelled, and integrates to $T/24\kappa Dd$ over $0<x<\infty$. In region I the frequency-dependent kernels add to $T/24\kappa Dd$ times
\begin{equation}
\frac{3}{4\pi^2}\!\int\!\rmd u\,w(u)\Big[\frac{y^3}{(y^2+u^2)^2}-\frac{y}{y^2+u^2}\Big]=-\frac{3}{4\pi^2}\!\int\!\frac{\rmd u\,w\,yu^2}{(y^2+u^2)^2},
\label{eq:sumI}
\end{equation}
which decays as $y^{-3}$, so that no matching is needed, and integrates to $-T/48\kappa Dd$ because $\int_0^\infty y\,u^2\rmd y/(y^2+u^2)^2=1/2$. Hence
\begin{equation}
\alpha_S+\alpha_C=\frac{\partial\sigma_2/\partial n_2}{e}\,\frac{T}{48\Deff}\Big[1+O\Big(\frac{\ln(T_0/T)}{\kappa d}\Big)\Big],
\label{eq:SCsum}
\end{equation}
which equals the leading term of the transferred-noise contribution \eqref{eq:alphaNasym}. Both terms are determined by the thermal population of the antisymmetric diffusive mode. The number of thermally excited modes is proportional to $\ln(T_0/T)$. It enters $\alpha_S$ and $\alpha_C$ with opposite signs and cancels in the transport coefficient. With logarithmic accuracy $\alpha_S=(\partial\sigma_2/\partial n_2)s_{12}/2e$ and $\alpha_C=-(\partial\sigma_2/\partial n_2)s_{12}/2e$. The force exerted on the carriers of layer 2 by the fluctuating field is balanced by the gradient of the correlation part of the chemical potential, which at fixed electrochemical potential is compensated by the internal electric field.

The terms of relative order $\ln(T_0/T)/\kappa d$ in Eqs.~\eqref{eq:alphaNasym}, \eqref{eq:SCsum}, and \eqref{eq:alphaKasym} also cancel in the sum. This follows from an exact relation for the sum of the four terms, which we now derive for identical layers. The equal-point correlator that enters the rectified current is $\langle\delta n_2\grad\delta\phi_2\rangle(\br)=\sum_j\int\rmd\br'\,\grad U_{2j}(\br-\br')\,C_{2j}(\br,\br')$, where $C_{2j}(\br,\br')$ is the equal-time correlator of the densities. To first order in $\grad T$ this correlator is the equilibrium function of $\br-\br'$ taken at the temperature of the midpoint, $T[(\br+\br')/2]$. The remaining part of the gradient correction is odd in $\br-\br'$, and for identical layers in a common gradient it does not contribute to the equal-time correlator. We expand the temperature of the midpoint around the point $\br$ and use that $\grad U_{2j}$ is odd in $\br-\br'$. This gives
\begin{equation}
\begin{aligned}
\langle\delta n_2\grad\delta\phi_2\rangle&=\grad T\,\partial_T\Pi ,\\
\Pi&=\frac14\!\int\!\frac{\rmd^2q\,\rmd\omega}{(2\pi)^3}\big[C_{22}U_{22}+(1-qd)C_{21}U_{12}\big] ,\end{aligned}
\label{eq:Pi}
\end{equation}
where $C_{ij}$ are the equilibrium correlators of Eq.~\eqref{eq:C}. The quantity $\Pi$ is the interaction part of the pressure of layer 2, as follows from the virial theorem. According to Eq.~\eqref{eq:rect}, the sum $\alpha_N+\alpha_S$ is $e^{-1}(\partial\sigma_2/\partial n_2)\,\partial_T$ of the interlayer part of $\Pi$, i.e.\ of the difference between $\Pi$ of the double layer and of an isolated layer. We now use the fluctuation-dissipation theorem for $C_{ij}$ and the channels of Eq.~\eqref{eq:modes}, and add Eqs.~\eqref{eq:Cmodes} and \eqref{eq:Kmodes}. The result is $\alpha_D=e^{-1}(\partial\sigma_2/\partial n_2)\,\partial_T\mathcal W$ with
\begin{equation}
\mathcal W=\frac{1}{4\pi}\!\int\!\frac{\rmd^2q}{(2\pi)^2}\!\int_0^\infty\!\rmd\omega\,n_B(\omega)\sum_mc_m\frac{\omega\,(q\,\partial_q\Gamma_m-2\Gamma_m)}{\Gamma_m^2+\omega^2} ,
\label{eq:W}
\end{equation}
where $m=+,-,s$ and $c_\pm=1$, $c_s=-2$. Integration by parts over $q$ replaces $\omega q\,\partial_q\Gamma_m/(\Gamma_m^2+\omega^2)$ by $2\arctan(\omega/\Gamma_m)$. Integration by parts over $\omega$ gives $\int_0^\infty\rmd\omega\,n_B\,\omega\Gamma_m/(\Gamma_m^2+\omega^2)=(T\partial_T-1)\int_0^\infty\rmd\omega\,n_B\arctan(\omega/\Gamma_m)$. With Eq.~\eqref{eq:Omegamodes} we find $\mathcal W=-(1-\frac12T\partial_T)\Omega_{12}^{\rm th}$ and
\begin{equation}
\alpha_D=\frac{1}{2e}\frac{\partial\sigma_2}{\partial n_2}\Big(s_{12}-T\frac{\partial s_{12}}{\partial T}\Big) .
\label{eq:thermo}
\end{equation}
Equation~\eqref{eq:thermo} holds for arbitrary $\kappa d$ and $T/T_0$ within the diffusive random-phase approximation, also for $\nu'\neq0$. The drag thermopower due to Gaussian density fluctuations is thus determined by the temperature dependence of the interlayer entropy. For $T\ll T_0$ the evaluation of Eq.~\eqref{eq:Omegamodes} along the lines of Sec.~\ref{sec:screenterm} gives $\Omega_{12}^{\rm th}=-(T^2/24\Deff)[\ln(T_0/T)+c_\Omega]$, where $c_\Omega$ is a number of order unity. Then $s_{12}-T\partial_Ts_{12}=T/12\Deff$. The logarithm and the constant drop out, and
\begin{equation}
\alpha_D=\frac{\partial\sigma_2/\partial n_2}{e}\,\frac{T}{24\Deff},\qquad T\ll T_0 .
\label{eq:alphaDclosed}
\end{equation}
The corrections to Eq.~\eqref{eq:alphaDclosed} are small in $T/T_0$. There is no correction of relative order $\ln(T_0/T)/\kappa d$. For Drude layers with $\sigma=e^2\nu D$, $\partial\sigma/\partial n=e^2D/E_F$, $\nu D=k_Fl/2\pi$, and $\Deff\simeq\kappa dD$,
\begin{equation}
S_D=\frac{\alpha_D}{\sigma_2}=\frac{\pi}{12}\,\frac{k_B}{e}\,\frac{T}{E_F}\,\frac{1}{(k_Fl)(\kappa d)} .
\label{eq:SDclosed}
\end{equation}
The drag thermopower of the diffusive double layer is linear in temperature, has no logarithmic factor, and has the sign of the diffusion thermopower of the layer in which it is measured. Relative to the Mott thermopower of the same layer, $S^{\rm Mott}=(\pi^2/3)(k_B/e)(T/E_F)$ for a Drude metal with energy-independent scattering time, it is
\begin{equation}
\frac{S_D}{S^{\rm Mott}}=\frac{1}{4\pi}\,\frac{1}{(k_Fl)(\kappa d)} .
\label{eq:ratio}
\end{equation}
This ratio is independent of temperature.

\begin{figure*}[t]
\centering\includegraphics[width=0.95\textwidth]{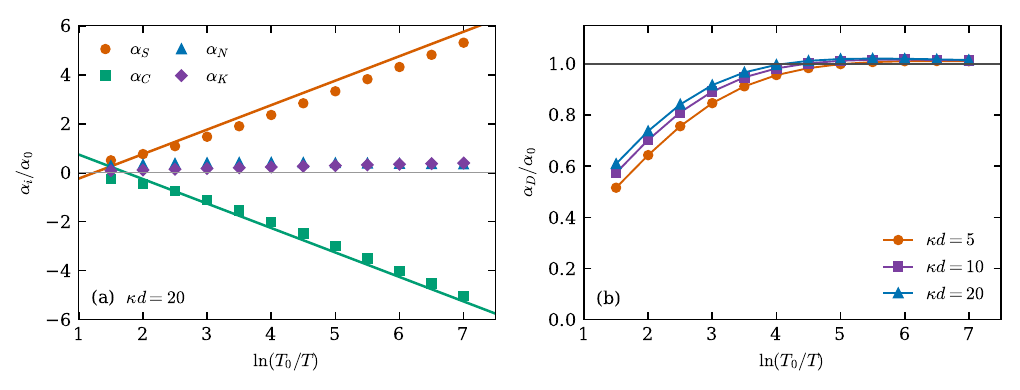}
\caption{Contributions to $\alpha_D$ calculated from Eqs.~\eqref{eq:alphaN}, \eqref{eq:alphaS}, \eqref{eq:alphaCrf}, and \eqref{eq:Kmodes} for identical layers, in units of $\alpha_0=(\partial\sigma_2/\partial n_2)T/24e\Deff$, as functions of $\ln(T_0/T)$. (a) The four terms at $\kappa d=20$ (symbols). The lines are the asymptotic forms \eqref{eq:alphaSclosed} and \eqref{eq:alphaCclosed}. (b) The total $\alpha_D$ for $\kappa d=5$, $10$, and $20$ (symbols). The horizontal line is Eq.~\eqref{eq:alphaDclosed}.}
\label{fig:terms}
\end{figure*}

We evaluated Eqs.~\eqref{eq:alphaN}, \eqref{eq:alphaS}, \eqref{eq:alphaCrf}, and \eqref{eq:Kmodes} numerically for identical layers with the bilayer random-phase functions of Sec.~\ref{sec:coulomb}. The result is shown in Fig.~\ref{fig:terms}. The terms $\alpha_S$ and $\alpha_C$ follow Eqs.~\eqref{eq:alphaSclosed} and \eqref{eq:alphaCclosed}. The terms $\alpha_N$ and $\alpha_K$ are smaller. The sum of the four terms coincides with Eq.~\eqref{eq:thermo}. It increases with decreasing temperature and reaches the value \eqref{eq:alphaDclosed} at $T\simeq0.02\,T_0$. At $T=0.1\,T_0$ it is about $0.8$ of this value. The dependence on $\kappa d$ is weak. The decrease at higher temperatures is due to the crossover at $T\sim T_0$.

We now comment on the Onsager relation. The coefficient $\alpha_D$ has been obtained from the current response to a temperature gradient. Its Onsager partner, the interlayer Peltier coefficient, is the heat current of one layer induced by an electric field in the other. The classical energy current of the Boltzmann-Langevin theory does not give this coefficient. It contains a contribution of the zero-point fluctuations of the driven layer, which does not vanish at $T=0$. A transport coefficient must vanish in this limit. The reason was identified in Ref.~\cite{Cooper1997}. The energy current of an interacting system contains a non-transport part, which has to be subtracted. For a steady state with a current this subtraction is not defined by equilibrium thermodynamics. The proper heat-current operator of the sigma model can be constructed with Luttinger's gravitational potential \cite{Luttinger1964,Schwiete2024,Jitu2024}, which in the Keldysh formulation acts as a local dilation of time and reduces, on the saddle point, to the temperature derivative of the distribution function. This calculation is left for future work. It does not affect the results for the Seebeck coefficient.

\subsection{Relation to the diagrammatic theory}
\label{sec:kubo}

We now compare our results with those of the diagrammatic approach based on the Kubo formula. For the drag resistivity the two approaches give the same result. Equation~\eqref{eq:rhoD} coincides with the Kubo formula of Refs.~\cite{Kamenev1995,Flensberg1995}, and Eq.~\eqref{eq:KO} is the result of Ref.~\cite{Kamenev1995}. In the ballistic limit Eq.~\eqref{eq:rhoD} gives the result of Ref.~\cite{Jauho1993}. The interlayer heat transfer \eqref{eq:nfht} coincides with the known formula \cite{Polder1971,Mahan2017,Kamenev2023}.

For the thermoelectric coefficient our calculation accounts for Gaussian fluctuations of the density. In the diagrammatic language this corresponds to the ring diagrams of the random-phase approximation with one vertex of particle-hole asymmetry in layer 2. The result is the thermodynamic expression \eqref{eq:thermo} with the potential $\Omega_{12}$ of Eq.~\eqref{eq:Omega12}.

The interaction corrections to the thermopower of a single disordered layer were calculated in Refs.~\cite{Schwiete2024,Jitu2024} from the sigma model with particle-hole asymmetry, to first order in $1/k_Fl$. In addition to the terms related to the correction to the conductivity, the result of these works contains a contribution of real processes with energy transfer of order $T$. This contribution is proportional to $\ln(D\kappa^2/T)$ and comes from the momenta $\omega/D\kappa<q<(\omega/D)^{1/2}$. This contribution is beyond the Gaussian fluctuations of the density and is not contained in Eqs.~\eqref{eq:BLsystem}. For a single layer the sum of the terms considered in the present work has no logarithm and does not reproduce it.

In a double layer the intralayer interaction that enters these diagrams is $V_{22}$. It differs from the interaction of an isolated layer at $q\lesssim1/d$. The contribution of real processes to the thermopower of a layer therefore also has an interlayer part. For $T\ll T_0$ the antisymmetric mode changes the lower limit of the relevant momenta from $\omega/D\kappa$ to $(\omega/\Deff)^{1/2}$ in one of the two channels of Eq.~\eqref{eq:channels}. An estimate based on this change gives an interlayer correction to the thermopower of relative order $\ln(T_0/T)/k_Fl$, which does not contain the parameter $1/\kappa d$. This contribution is not included in $\alpha_D$ calculated above. Its calculation requires the one-loop analysis of Refs.~\cite{Schwiete2024,Jitu2024} for the double layer and is beyond the scope of the present work. Equations~\eqref{eq:alphaDclosed}--\eqref{eq:ratio} thus give the contribution of Gaussian density fluctuations to the drag thermopower.

\section{Summary and perspective}
\label{sec:summary}

We derived the Boltzmann-Langevin equations for Coulomb-coupled disordered layers from the Keldysh nonlinear sigma model. The equations include the particle-hole asymmetry and the Doppler shift of the fluctuation spectrum in a layer that carries a current. We used them to calculate the thermoelectric drag of electron double layers in the diffusive regime. The theory reproduces the drag resistivity in the same limit of parameters. For a temperature gradient common to the two layers, the interlayer contribution to the thermoelectric coefficient of a layer consists of four terms. These are the rectification of the transferred noise gradient, $\alpha_N$, the change of the rectification of the layer's own noise gradient due to interlayer screening, $\alpha_S$, and the thermodynamic terms $\alpha_C$ and $\alpha_K$, which are due to the temperature dependence of the interlayer correlations. The logarithms of the individual terms cancel, and the sum is determined by the interlayer entropy, Eq.~\eqref{eq:thermo}. The drag thermopower, Eqs.~\eqref{eq:alphaDclosed} and \eqref{eq:SDclosed}, is linear in temperature and has no logarithm. It has the sign of the diffusion thermopower of the layer in which it is measured. Relative to the Mott thermopower of that layer it is $1/[4\pi(k_Fl)(\kappa d)]$, independent of temperature.

The thermoelectric drag differs from the drag resistance in two respects. The first is the dependence on the interlayer separation. The drag resistivity is built from two momentum-transfer vertices, and each of them supplies a power of the momentum $q$ to the response kernel; combined with the screened interlayer interaction this produces the suppression by $1/(\kappa d)^2$ in the diffusive regime and by $1/(\kappa d)^2(k_Fd)^2$ in the ballistic one. In the thermoelectric drag one of the momentum vertices is replaced by the temperature derivative of the noise intensity, which carries no power of $q$, and the suppression is reduced to a single power of $1/\kappa d$. The second is the dependence on the carrier density and on the disorder. Since the screening wave vector of a two-dimensional parabolic band is density independent, the drag resistivity scales as $T^2/E_F^2(k_Fl)^2$ and the drag thermopower as $T/E_F(k_Fl)$. The drag thermopower thus contains one power of $T/E_F$ and one power of $1/k_Fl$ less than the drag resistivity. The ratio $\rho_D/\rho$ contains the factor $(T/E_F)^2$, whereas $S_D/S^{\rm Mott}$ is independent of temperature.

As an estimate, consider a GaAs double layer. The electrons occupy the lowest subband of the $\Gamma$ valley with the isotropic effective mass $m=0.067\,m_e$, and the dielectric constant is $12.9$, so that the model of a single parabolic band applies. For the carrier density $n=1.5\times10^{11}$~cm$^{-2}$ in each layer one has $E_F\simeq5$~meV $\simeq60$~K and $\kappa=2/a_B^*\simeq0.2$~nm$^{-1}$, where $a_B^*\simeq10$~nm is the effective Bohr radius. A mean free path $l=50$~nm corresponds to the mobility $\mu\simeq8\times10^3$~cm$^2$/Vs, and gives $k_Fl\simeq5$ and $\hbar/\tau\simeq25$~K. The condition $l\ll d$ requires $d\simeq60$--$100$~nm, i.e.\ $\kappa d\simeq12$--$20$, and the interlayer diffusion scale is $T_0=\Deff/d^2\simeq100$--$60$~K. The conditions $T\ll\hbar/\tau$ and $T\ll T_0$ are met for $T\lesssim5$~K, which is the range of Fig.~\ref{fig:terms}. Equation~\eqref{eq:ratio} gives $S_D/S^{\rm Mott}\simeq10^{-3}$. With $S^{\rm Mott}\simeq5$~$\mu$V/K at $T=1$~K for these parameters, the drag thermopower is $S_D\simeq5$~nV/K at $1$~K. For a temperature difference of $0.2$~K across the sample the thermovoltage is about $1$~nV, which is comparable to the voltages measured in drag experiments. For the same device $\rho_D/\rho\simeq(\pi/24)(T/E_F)^2\ln(T_0/T)/[(\kappa d)^2k_Fl]\simeq10^{-6}$ at $T=5$~K, and smaller at lower temperatures. Relative to the single-layer coefficients, the drag thermopower is thus much larger than the drag resistance. These numbers refer to the contribution of Gaussian density fluctuations. The contribution of real processes discussed in Sec.~\ref{sec:kubo} is not included in this estimate and can be larger.

In the experiment of Ref.~\cite{Hu2017} the counterflow Seebeck coefficient of bilayer-graphene double layers was measured at temperatures between $50$ and $300$~K. No interlayer contribution was resolved for any combination of carrier polarities, which is consistent with the weak drag in those samples. This experiment is not in the regime of the present theory. The layers are not diffusive on the scale of the interlayer separation, and the temperature is not small compared with $T_0$. The following features of our result can be tested experimentally. First, the interlayer contribution to the thermopower of a layer is proportional to the particle-hole asymmetry of that layer, $(\partial\sigma_i/\partial n_i)/e\sigma_i$, and has the sign of its diffusion thermopower. In the counterflow configuration the measured quantity is the difference of the Seebeck coefficients of the two layers. For two layers with carriers of the same polarity and similar densities the interlayer contributions are nearly equal and cancel. For an electron layer and a hole layer they have opposite signs and add. The electron-hole configuration is therefore more favorable. The intrinsic thermopowers of the two layers also add in this configuration, and the interlayer part has to be separated from them by other means. Second, the contribution of Gaussian fluctuations is linear in temperature for $T\lesssim0.02\,T_0$ and falls below the linear law at higher temperatures, Fig.~\ref{fig:terms}(b). Third, it is proportional to $1/\kappa d$. Fourth, the terms can be separated by the temperature gradients. If only layer 2 has a temperature gradient, the response is given by $\alpha_S+\alpha_C+\alpha_K$. If only layer 1 has a temperature gradient, it is given by $\alpha_N$. Equation~\eqref{eq:SDclosed} expresses the contribution of Gaussian density fluctuations through the carrier density, the mobility, and the interlayer separation, which are measured independently. It contains no fitting parameters.

The ratio $S_D/S_2$ is small. The drag thermopower therefore has to be separated from the intrinsic thermopower of the layer within one device. In GaAs double wells with independent gates this can be done in two ways. One is to measure $S_2$ with the partner layer populated and with the partner layer depleted, at the same $n_2$. This corresponds to the definition of $\alpha_D$ in Eq.~\eqref{eq:linresp}. The other is to vary, or to modulate, the density of the partner layer at fixed $n_2$, so that $\partial S_2/\partial n_1$ is a purely interlayer quantity, in the same way as the drag resistance is measured as a function of the density of the drive layer. In both cases $n_2$ has to be kept fixed with high accuracy, because the Mott thermopower is proportional to $1/E_F$. Both methods give the complete interlayer contribution, which includes the terms discussed in Sec.~\ref{sec:kubo}. If only one layer is heated and the thermovoltage of the other is measured, the signal contains only $\alpha_N$. Such a measurement requires a device shorter than the healing length $\ell_h$ and thermometry of the heated layer.

The theory can be extended in several directions. For nonidentical layers, including layers with carriers of opposite polarity, the contributions are given by the general expressions \eqref{eq:alphaN}, \eqref{eq:alphaS}, \eqref{eq:alphaCrf}, and \eqref{eq:alphaK} with the corresponding screening matrix. The relation \eqref{eq:thermo} was derived for identical layers. The extension to the ballistic regime and to the collision-dominated regime requires the intralayer collision sources in the Langevin theory \cite{Chen2015}, and the extension to graphene near charge neutrality requires the two-fluid structure of the polarization. The interlayer part of the contribution of real processes to the thermopower, Sec.~\ref{sec:kubo}, requires the one-loop calculation for the double layer. The Onsager partner of the drag thermopower, the interlayer Peltier coefficient, requires the heat-current operator of the sigma model constructed with Luttinger's gravitational potential, together with the subtraction of the non-transport part of the energy current of the coupled layers, as discussed at the end of Sec.~\ref{sec:closed}. The relation between the fluctuation-induced thermoelectric coefficient and the entropy, Eq.~\eqref{eq:thermo}, may hold beyond the diffusive random-phase approximation. It would be useful to derive it from the structure of the transport currents \cite{Cooper1997}.

\begin{acknowledgments}
This work was supported by National Science Foundation Grant No. DMR-2452658 and H. I. Romnes Faculty Fellowship provided by the University of Wisconsin-Madison Office of the Vice Chancellor for Research and Graduate Education with funding from the Wisconsin Alumni Research Foundation. 

The author acknowledges the use of Anthropic's Claude (Fable 5.2) in the preparation of this manuscript, including numerical integrations, figure generation, as well as symbolic verification and extension of analytical results derived by the author. The author conceived the project and conducted the original research.
\end{acknowledgments}

\bibliography{refs}

\end{document}